\documentclass[aps,twocolumn,pra,superscriptaddress,amsmath,showpacs,tightenlines,pdflatex,longbibliography]{revtex4-2}
\usepackage{amssymb}
\usepackage{amsmath}
\usepackage{dcolumn}
\usepackage{graphicx}
\usepackage{mathrsfs}
\usepackage{appendix}
\usepackage{graphicx}
\usepackage{booktabs}
\usepackage{color}
\usepackage{bm}
\usepackage{subcaption}
\usepackage{url}
\usepackage{ragged2e}
\usepackage[colorlinks]{hyperref}
\hypersetup{%
    plainpages=true,
    breaklinks=true,
    hypertexnames=false,
    pageanchor=true,
    colorlinks=true,
    linkcolor={blue},
    citecolor={blue},
    urlcolor={blue},
    anchorcolor={black}
}

\makeatletter
\long\def\@makecaption#1#2{
    \vskip\abovecaptionskip
    \noindent\small \justify #1: #2\par
    \vskip\belowcaptionskip
}
\makeatother

\begin{document}

\title{Ultrafast wireless charging and high ergotropy in Maxwell fish-eye quantum batteries}
\author{Zhe-Qi Yang}
\affiliation{Fujian Key Laboratory of Quantum Information and Quantum Optics, College of Physics and Information Engineering, Fuzhou University, Fuzhou, Fujian 350108, China}
\author{Xiao-Yu Bi}
\affiliation{Fujian Key Laboratory of Quantum Information and Quantum Optics, College of Physics and Information Engineering, Fuzhou University, Fuzhou, Fujian 350108, China}
\author{Zhi-Rong Zhong}
\email{zhirz@fzu.edu.cn}
\affiliation{Fujian Key Laboratory of Quantum Information and Quantum Optics, College of Physics and Information Engineering, Fuzhou University, Fuzhou, Fujian 350108, China}

\date{\today }

\begin{abstract}
We propose and theoretically demonstrate a novel quantum battery designed to achieve ultrafast wireless charging and high ergotropy. The system integrates a charger and a battery with a two-dimensional (2D) Maxwell fish-eye lens. By strongly coupling the charger and the battery to cavity fields that utilize multimode interference, a directional flying photon wave packet is synthesized. The mechanism enables long-distance energy transfer without direct interaction or entanglement, effectively converting localized synchronous oscillation into propagating energy transport. This architecture offers three critical advantages over conventional quantum batteries: (i) high ergotropy extraction ratio even under dissipation, (ii) ultrafast wireless charging, and (iii) supports sequential multi-load charging via repeated excitation of the charger. Our work provides an efficient, scalable route for wireless quantum battery charging and opens new perspectives for multimode quantum optics in energy storage.

\end{abstract}

\maketitle

Contemporary research in energy storage and conversion technologies, such as solar photovoltaic cells \cite{Jeong2021} and wireless charging systems \cite{electronics11091355}, represents a prominent area of scientific inquiry. Among these advancements, the quantum battery (QB), a novel quantum device designed for energy storage and release, has demonstrated  to improve charging efficiency~\cite{PhysRevE.87.042123,PhysRevLett.131.030402}. The field gained significant momentum in 2018, when Ferraro et al. demonstrated superextensive charging power in a solid-state QB~\cite{PhysRevLett.120.117702}. As the most distinctive feature of QBs, this superextensive scaling has since been extensively studied~\cite{PhysRevA.97.022106,PhysRevLett.125.236402,PhysRevLett.134.130401,PhysRevB.105.115405,PhysRevA.107.042419,PhysRevApplied.14.024092,Crescente_2020,PhysRevA.106.032212,kzvn-dj7v}. The most prominent example is the Dicke QB, based on the Dicke model, where $N$ two-level atoms are collectively coupled to a single-mode cavity field~\cite{PhysRev.93.99}. The Dicke model achieves a global acceleration of the charging time and the charging power is enhanced by a factor of $\sqrt{N}$ over that of the parallel charging protocol. Beyond the Dicke model, QBs have also been investigated in other platforms, including the Tavis-Cummings model~\cite{PhysRevA.104.043706,PhysRevA.111.022222}, the harmonic oscillator model \cite{kzvn-dj7v,PhysRevA.108.052218,PhysRevB.98.205423,Cavaliere2025}, and the spin-chain model~\cite{PhysRevA.97.022106,PhysRevLett.133.197001,PhysRevA.106.032212,PhysRevB.104.245418}. On the other hand, under unitary evolution, the total stored energy of a quantum system cannot be directly equated to the work extractable from it. This motivates the concept of ergotropy in quantum thermodynamics, which quantifies the maximum work extractable via unitary cyclic operations \cite{Allahverdyan2004}. Determining and maximizing the ergotropy of QBs has therefore become a central goal in current QB research \cite{PhysRevLett.122.047702,PhysRevLett.111.240401,Touil_2022,PhysRevLett.127.210601,PhysRevA.109.052206}.

Wireless charging technology, which holds considerable practical value, has seen numerous related schemes proposed in recent years \cite{Kamin_2020,PhysRevA.102.052223,PhysRevLett.132.090401,8xsm-5mb6,PhysRevA.111.042216}. However, current wireless charging schemes for QBs are still immature; most of them rely on structured environments as intermediaries, and suffer from low extractable work and long charging times. A common constraint of these schemes is that energy is exchanged through globally synchronous interactions---the charger and battery are locked into continuous coherent oscillations, in other words, there exists entanglement dynamics within the system, making it difficult to extract work from the battery. For example, the maximum extractable work in Ref.~\cite{PhysRevLett.132.090401} accounts for only $60\%$ of the total energy, while that in Ref.~\cite{PhysRevA.111.042216} is $80\%$, and this fraction decreases significantly with increasing system size. To circumvent this constraint, we here explore a physically distinct mechanism rooted in multimode interference \cite{PhysRevA.46.R5338,PhysRevA.106.062201,PhysRevA.89.033820}. In classical physics, when multiple frequency modes are coherently excited, their interference produces a beat pattern in time, forming a spatially localized wave packet that propagates at a finite speed. This classical picture extends naturally to quantum optics: when an excited atom interacts with a multimode cavity field, the excitation is coherently distributed among the different modes, forming a multimode single-photon state. Through coherent mode interference, this state synthesizes the excitation into a single-photon wave packet flying through the cavity. In stark contrast to global synchronous exchange typical of conventional schemes---where energy oscillates back and forth without spatial propagation---\textit{the wave packet here physically travels from the charger to the battery}. This mechanism eliminates entanglement between the charger and battery during the transfer window, significantly increasing the extractable work, while the directional transport enables genuine wireless charging.

The Maxwell fish-eye (MFE) lens exhibits a radially inhomogeneous refractive index such that any light ray originating from an interior point is perfectly refocused at its antipodal point. Owing to their superior performance, the MFE lens has been investigated in diverse contexts, including perfect imaging \cite{ZHAO2024111232,Merlin_2011,PhysRevA.81.011804,Tyc2011}, photonic devices \cite{GILARLUE2018154,Headland:20,Kurt:12}, and quantum mechanics \cite{PhysRevA.79.052116,PhysRevD.84.081701,PhysRevA.98.033803}. Notably, a recent study employed the MFE lens as a resonant cavity and, achieved excitation transfer between two distant atoms through the coupling between atoms and multiple cavity modes \cite{PhysRevLett.132.013602}. Inspired by this, the MFE lens system provides an excellent platform for realizing efficient wireless charging schemes via multimode interference.

In this work, we propose a fundamentally different wireless quantum battery charging scheme based on multimode interference in a MFE lens system, enabling both high ergotropy extraction ratio and ultrafast charging. By spectrally engineering the coupling between the atoms and the cavity modes, the intracavity light field exhibits strong non-Markovian effects. These non-Markovian effects allow the cavity modes to temporarily store energy from the charger and subsequently transfer it to the battery. Meanwhile, multimode interference focuses the charger’s excitation into a propagating wave packet that is perfectly reabsorbed by the battery at the antipodal point. Unlike conventional single-mode cavity schemes, where energy transfer relies on global vacuum Rabi oscillations and strong charger-battery entanglement, our approach employs flying wave packets that remain dynamically detached from both subsystems during propagation. This suppresses charger-battery entanglement, enhancing extractable work while significantly reducing charging time. Moreover, because the charger returns to its ground state immediately after emission, it can sequentially charge additional batteries before the previous transfer is completed, providing a scalable route toward one-to-many and many-to-many quantum battery networks.

\begin{figure}[t]
    \centering
    \captionsetup[subfigure]{labelformat=empty}
    \begin{subfigure}[t]{0.55\columnwidth}
        \centering
        \includegraphics[width=\textwidth]{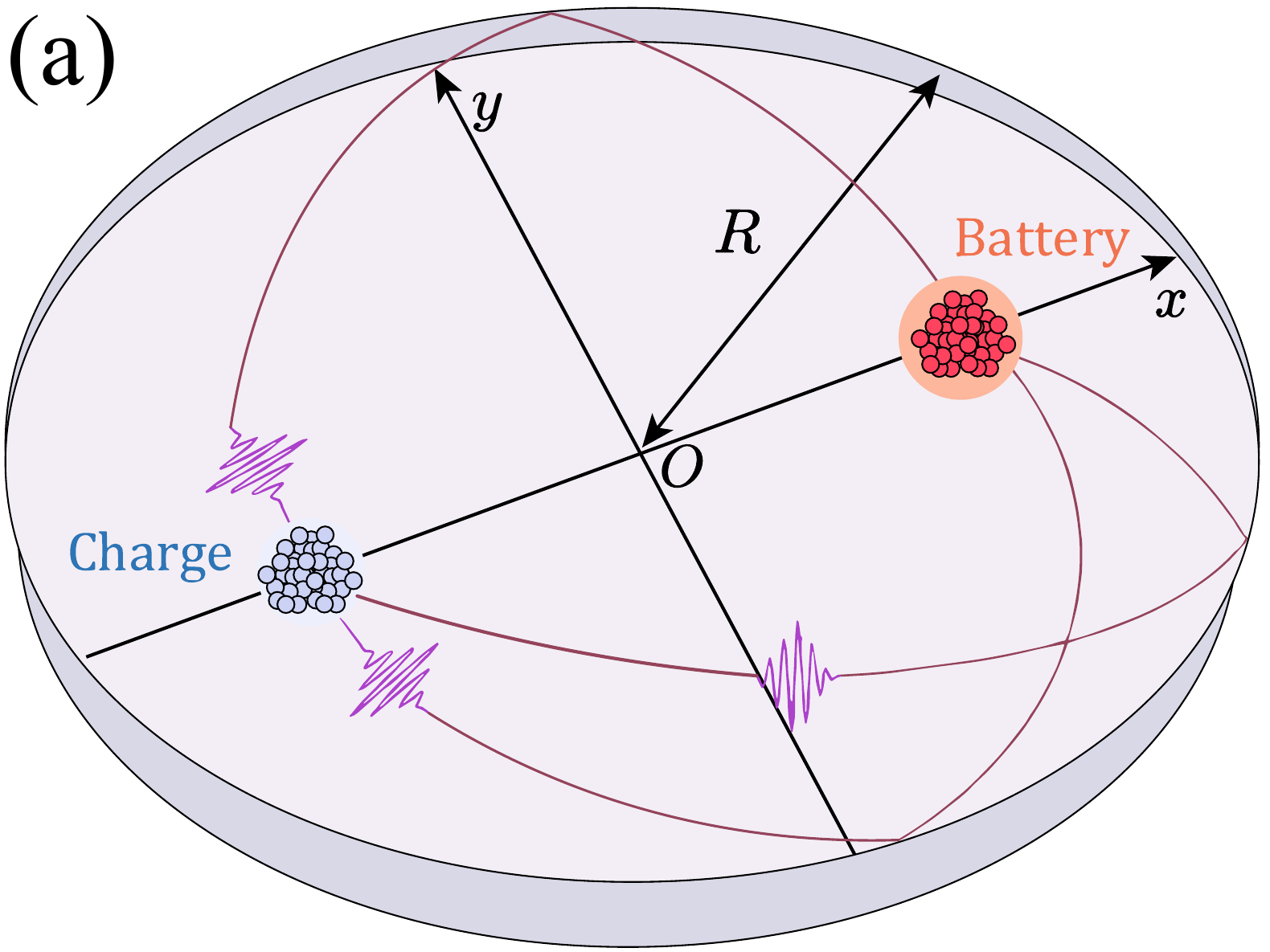}
        \caption{}
        \label{fig:fig1a}

    \end{subfigure}
    \vspace{-5mm}
    \begin{subfigure}[t]{0.35\columnwidth}
        \centering
        \includegraphics[width=\textwidth]{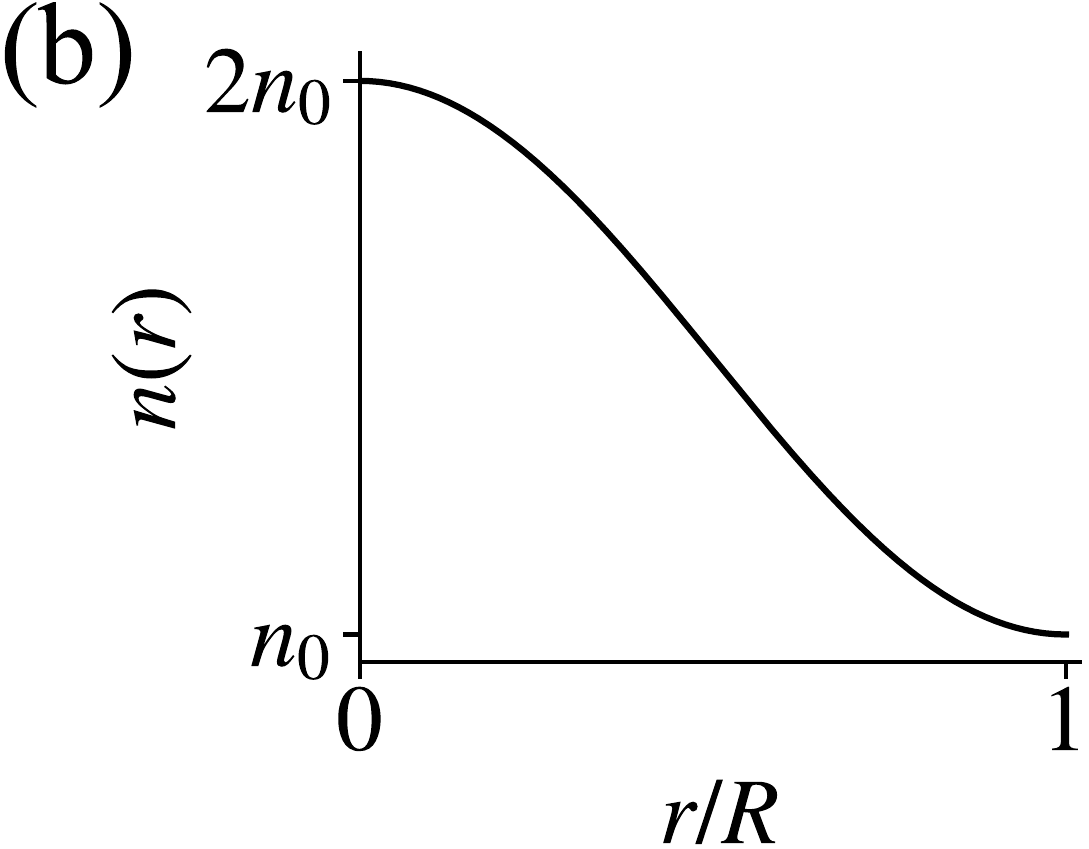}
        \caption{}
        \label{fig:fig1b}
    \end{subfigure}
\vspace{-3mm}

    \caption{(a) Schematic of the system, consisting of a 2D Maxwell fish-eye lens, a charger, and a battery. Owing to the radial refractive index gradient, all rays emitted from the atomic ensemble representing the charger form arcs and eventually converge at the battery. Moreover, all optical paths that undergo reflection at the lens boundary have the same optical length. The charger and the battery are placed symmetrically with respect to the center of the lens. (b) Radial refractive index gradient within the lens.}

    \label{fig:fig1}
\end{figure}

\textit{Model}.---We consider both the charger and the battery as two-level systems. The entire system consists of these two-level atoms and the quantized field, with the Hamiltonian written as ($\hbar=1$)
\begin{align}
 H &=\omega_0 \sum_j^{N}\sum_{k=b,c}  |e_{jk}\rangle \langle e_{jk}| + \sum_{lm} \omega_l a_{lm}^\dagger a_{lm} \nonumber \\
   &- \sum_j^{N}\sum_{k=b,c} \boldsymbol{d}_{jk} \cdot \boldsymbol{E}(\boldsymbol{r}_{jk}), \label{eq1}
\end{align}
where $\omega_0$ is the atoms' transition frequency and $\omega_l$ are the cavity modes' frequencies. $|e_{jk}\rangle$ ($|g_{jk}\rangle$) denotes the excited (ground) state of an atom, where in the subscript $k$, $b$ ($c$) indicates the battery (charger), and $j$ denotes the number of atoms it contains. $a_{lm}$ is the annihilation operator of an eigenmode of the lens labeled by ($l, m$). The atomic dipole moment is $\boldsymbol{d}_{jk}=d_z (\sigma_{jk}^{\dagger} +\sigma_{jk})\hat{\boldsymbol{z}}$ with $\sigma_{jk}=|g_{jk}\rangle \langle e_{jk}|$, and $\boldsymbol{E}(\boldsymbol{r}_{jk})$ is the electric field operator at position $\boldsymbol{r}_{jk}$ in the lens.

We consider a MFE lens with radial refractive index $n(r)=\frac{2n_0}{1+(r/R)^2}$, where $R$ is the lens radius, $r$ is the distance from the center, and we set $n_0=1$ (see Fig.~\ref{fig:fig1}). Treating the MFE lens as a cavity, the transverse eigenmodes $\boldsymbol{f}_{lm}(\boldsymbol{r})$ of this cavity are analytic \cite{PhysRevA.98.033803}. The modes $\boldsymbol{f}_{lm}$ are labeled by the index $l=1,2,3,...$, with angular index $m=-(l-1), -(l-3), ...,(l-1)$, and the corresponding eigenfrequency of modes are $\omega_l=c\sqrt{l(l+1)/(Rn_0)}$. The electric field operator of the transverse electromagnetic field coupled to the atoms can then be written as
\begin{align}
 \boldsymbol{E}(\boldsymbol{r}) = i \sum_{lm} \sqrt{\frac{\omega_l}{2 \epsilon_0}} a_{lm} \boldsymbol{f}_{lm}(\boldsymbol{r}) + \mathrm{H.c.}, \label{eq2}
\end{align}
where $\epsilon_0$ is the vacuum permittivity. We set $g=d_z\sqrt{\omega_0^3/(\epsilon_0 bc^2)}$ as a coupling constant independent of the cavity mode, where $b$ is the transverse thickness of the lens. By applying the rotating wave approximation, Eq.~(\ref{eq1}) can then be written as
\begin{align}
 H &= \omega_0 \sum_{j,k}  |e_{jk}\rangle \langle e_{jk}| + \sum_{lm} \omega_l a_{lm}^\dagger a_{lm} \nonumber \\
&- i\sum_{j,k} \sum_{lm} \left[ g_{lm}^{(jk)} \sigma_{jk}^+ a_{lm} - g_{lm}^{(jk)*} \sigma_{jk}^- a_{lm}^\dagger \right], \label{eq3}
\end{align}
where $g_{lm}^{(jk)}=g\sqrt{\omega_l c^2 b /(2 \omega_0^3)} J(\omega_l)\boldsymbol{f}_{lm}(\boldsymbol{r}_{jk})\hat{\boldsymbol{z}}$ is the coupling strength, and it should be noted that the $l$-th cavity mode is $l$-fold degenerate. Here we have introduced a Gaussian cutoff $J^2(\omega_l) = \exp[-(\omega_l-\omega_0)^2/(2\omega_c^2)]$ with cutoff frequency $\omega_c$ \cite{PhysRevA.89.033820}. Gaussian cutoff ensures that the energy pulse emitted by the charger and that absorbed by the battery are time-reversal symmetric in the time domain, enabling the energy to be perfectly absorbed by the battery. This truncation scheme can be realized via spectral engineering techniques, such as fast frequency modulation \cite{Lukin2020}, symmetry-selective coupling \cite{PhysRevLett.129.123604}, and double-slit qubits~\cite{PhysRevX.9.021056}. The discussion on other cutoff methods is provided in the Supplemental Material \cite{SM_PRL}. 

\begin{figure}[t]
    \centering
    \begin{minipage}[t]{1\columnwidth}
        \centering
        \includegraphics[width=\textwidth]{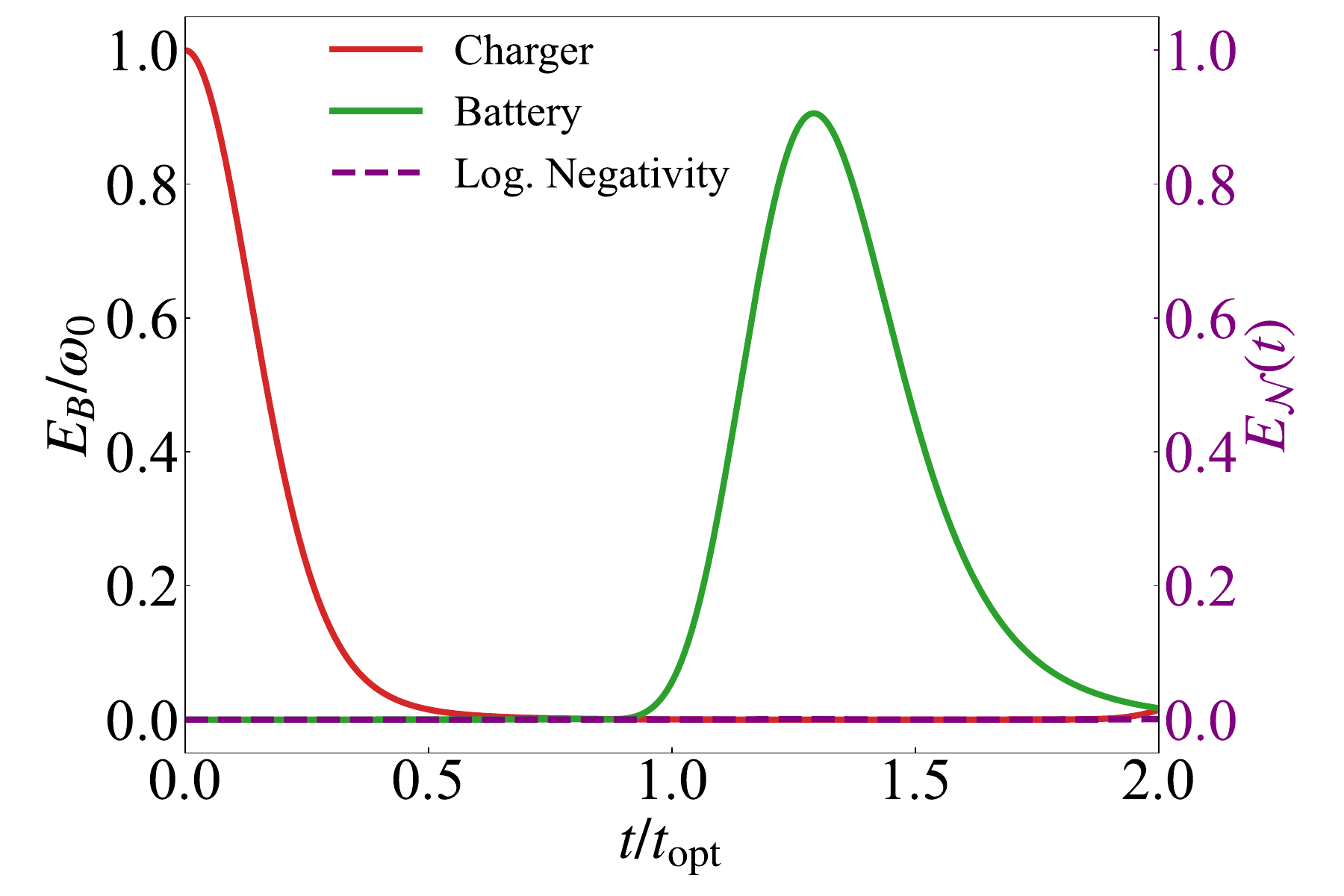}

        \label{fig:2}
    \end{minipage}
       \vspace{-7mm}
     \caption{The time evolution of the charger energy, the battery energy, and the bipartite entanglement between the charger and the battery. The left black axis denotes energy, and the right purple axis denotes logarithmic negativity. The parameters are $g/\omega_0=0.33$, $\omega_c/\omega_0=0.06$, $l_{\max}=70$ and $R=7.2\lambda_0$ ($\lambda_0 = 2\pi c/\omega_0$). It is important to emphasize that the coupling constant $g$ here is not equal to the actual coupling strength $g_{lm}^{(jk)}$, which is reduced by various factors, such as the mode function $\boldsymbol{f}_{lm}(\boldsymbol{r}_{jk})$ and the truncation function $J(\omega_l)$. If near-resonant modes are considered, then $g/\omega_0=0.33$ corresponds to a coupling strength $g_{lm}^{(jk)}/\omega_0  \approx  0.02$ (see the Supplementary Material for detailed calculations and explanations~\cite{SM_PRL}). $l_{\max}$ denotes the maximum truncation number of the mode index $l$. The charger and the battery are positioned on the same diameter inside the lens, symmetric about the center, each at a distance $r=0.6R$ from the center. The distance between the charger and the battery is $D=2r=8.64\lambda_0$. We note that natural units are used throughout the numerical simulations presented in this work.}
    \label{fig:fig2}
\end{figure}

\textit{Numerical simulation}.---The energy stored in the battery can be expressed as $E_B=\omega_0 \sum_j^{N} \langle|e_{jb}\rangle \langle e_{jb}|\rangle$, where $\langle ... \rangle$ is the expectation value of the operator inside. The energy in the charger can be written in an analogous manner and will not be repeated here. We first consider the case $N=1$, i.e., both the charger and the battery consist of only a single atom each. Setting the initial state such that the charger carries a single excitation, the energy transfer process between the charger and the battery is illustrated in Fig.~\ref{fig:fig2}. As shown in the figure, the energy stored in the charger gradually decreases, and after a finite time the charger returns to its ground state. Notably, when the charger reaches its ground state, the battery remains in its ground state for an additional period of time, rather than exhibiting Rabi-oscillation-like behavior. This indicates that, after the charger transfers its energy to the cavity modes, the energy propagates through space for a duration $t_{\mathrm{opt}}$ before reaching the battery. $t_{\mathrm{opt}}=l_{\mathrm{opt}}/c$ denotes the time required for a photon to propagate from the charger to the battery, where $l_{\mathrm{opt}}=R \pi n_0$ \cite{PhysRevLett.132.013602}. After $t=t_{\mathrm{opt}}$, the energy of the battery begins to increase, indicating that the single-photon wave packet is absorbed by the battery after propagating over an optical path length. Therefore, the complete energy transfer process is as follows: the charger outputs energy to the multiple cavity modes for temporary storage; meanwhile, the energy propagates in space as a wave packet and, after a delay of $t_{\mathrm{opt}}$, reaches the battery end where it is absorbed. This feature originates from the interference of multiple cavity modes. Unlike the single-mode case, a photon simultaneously excites multiple modes of the cavity, and the resulting excited modes interfere with each other to form a moving wave packet. A quantitative description of multimode interference and the energy wave packet is provided in the Supplemental Material~\cite{SM_PRL}. It is anticipated that reducing the number of modes will gradually blur and dissolve the wave packet, and the cavity modes will increasingly act merely as a mediator coupling the charger and the battery. Ultimately, the behavior of the charger and the battery will degenerate into Rabi oscillations-completely synchronous, delay‑free sinusoidal oscillations. Detailed numerical simulations and discussions are provided in the Supplemental Material \cite{SM_PRL}. This propagation characteristic results in negligible entanglement between the charger and the battery, as illustrated by the purple dashed line in Fig.~\ref{fig:fig2}. We use logarithmic negativity $E_N$, a common measure of bipartite entanglement in quantum information, to quantify the entanglement between the charger and the battery \cite{PhysRevA.70.022318,4z8v-f6s5}. In theory, the energy should be completely absorbed by the battery, but the results shown in Fig.~\ref{fig:fig2} indicate only about $92\%$ absorption. This is because perfect time-reversal symmetry requires a continuous spectrum of $\omega_l$. However, for a cavity of finite size, the eigenmodes are discrete and finite, preventing perfect time-reversal symmetry and thus incomplete energy absorption.

For a system whose dynamics are restricted to unitary cycles, the energy stored in the battery may not be fully extractable. Therefore, the ergotropy $\mathcal{E}$ is defined as the maximum energy that can be extracted from the system via unitary operations, i.e., $\mathcal{E}(\rho) = \text{Tr}[H\rho] - \min_{U \in \text{SU}(d)} \{\text{Tr}[H U \rho U^\dagger]\}$ \cite{Allahverdyan2004,RevModPhys.96.031001}, where $\rho$ is the density matrix of the system and $U$ is taken from the unitary group $\text{SU}(d)$ to take over the minimization. The optimal unitary $\tilde{U}$ is yields the state $\tilde{\rho}=\tilde{U}\rho \tilde{U}^{\dagger}$, known as the passive state of $\rho$. By expanding $\rho$ in its eigenbasis as $\rho = \sum_n r_n |R_n\rangle\langle R_n|$ and $H$ in its eigenbasis as $H = \sum_m \varepsilon_m |\epsilon_m\rangle\langle \epsilon_m|$, and then reordering the eigenvalues such that $r_n \geq r_{n+1} (\forall n)$ and $\varepsilon_m \leq \varepsilon_{m+1} (\forall m)$, the corresponding passive state $\tilde{\rho}$ is given by $\tilde{\rho}=\sum_n r_n |\epsilon_n\rangle\langle \epsilon_n|$. The ergotropy can be written explicitly as $\mathcal{E} = \sum_m\varepsilon_m(\rho_{mm}-r_m)$, where $\rho_{mm} = \sum_n r_n \left| \langle R_n | \epsilon_m \rangle \right|^2$. For a QB, we primarily focus on the ergotropy of the battery itself, which can be written as $\mathcal{E}_B=\mathcal{E}(\rho_B)$, where $\rho_B$ is the reduced density matrix of the battery subsystem. For a quantum battery consisting of $N$ two-level units, the dimension of the Hilbert space on which $\rho_B$ is defined is $d=2^{N}$. The minimization in the definition of $\mathcal{E}_B$ is therefore performed over arbitrary global cyclic unitaries $U_B \in \text{SU}(2^N)$ acting collectively on all battery cells. This is the standard ergotropy definition and allows the extraction protocol to exploit all correlations among the cells. In general, due to the entanglement between the battery and the cavity modes, the actual extractable work is less than the energy stored in the battery itself, i.e., $\mathcal{E}_B \leq E_B$ \cite{PhysRevLett.122.047702}.

\begin{figure}[t]
    \centering
    \begin{minipage}[t]{1\columnwidth}
        \centering
        \includegraphics[width=\textwidth]{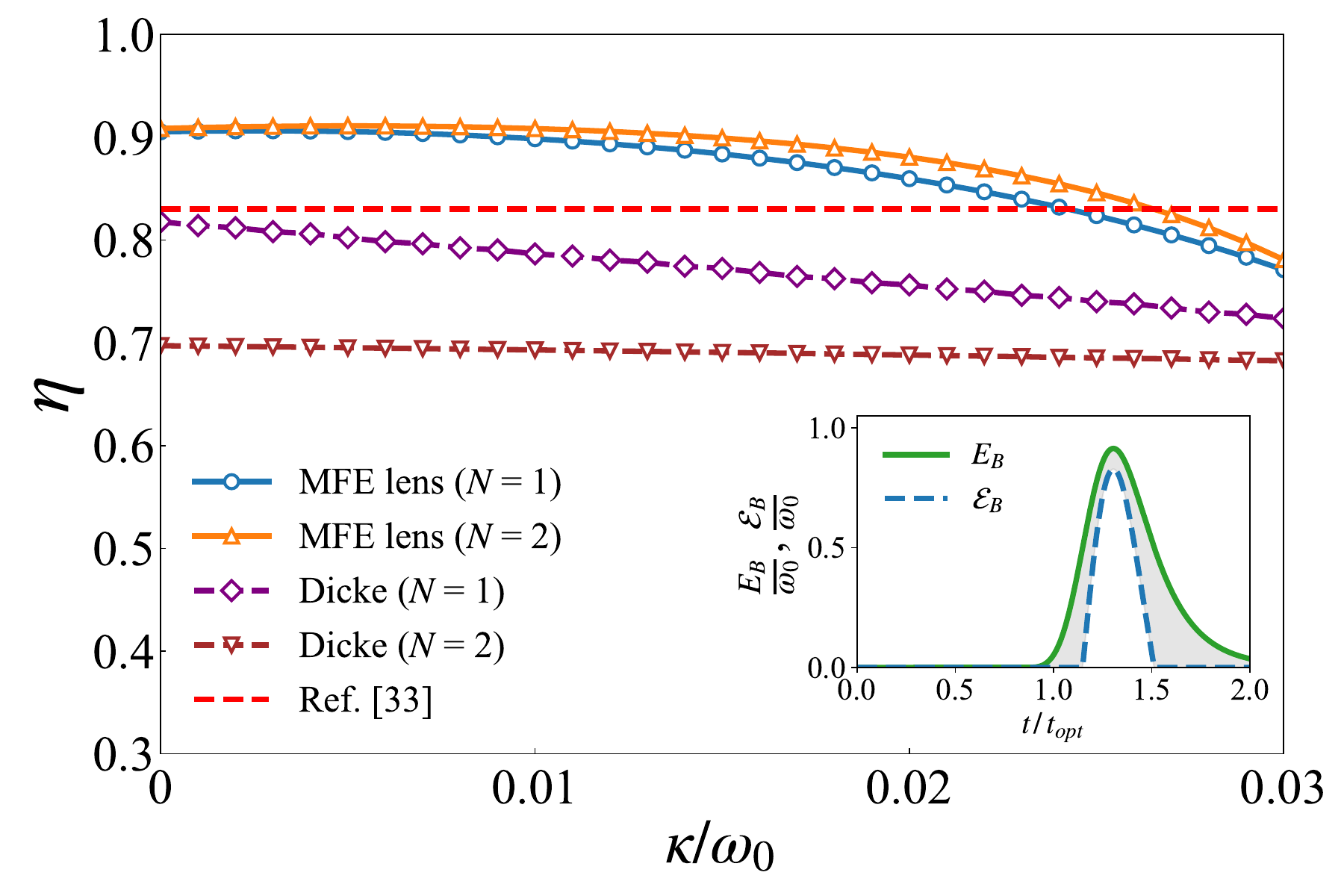}

        \label{fig:3}
    \end{minipage}
       \vspace{-7mm}
     \caption{The parameter $\eta$ as a function of $\kappa/\omega_0$ for different schemes. All other parameters of the MFE lens QB are identical to those in Fig.~\ref{fig:fig2}. For the work of Hu et al., we adopt the values from Fig. 2(a) of Ref.~\cite{PhysRevA.111.042216}, namely $R=20$ and $c_1=1.0$. We set the atom-cavity coupling strength as $g_D/\omega_0=0.33$ and the initial state to be a single‑photon Fock state. The relatively large coupling strength adopted in the Dicke model is chosen to make its charging time on a comparable scale to that of the MFE system, rather than to match the coupling parameters of the two models. Here, we give the Hamiltonian of the Dicke battery: ${H}_{\mathrm{Dicke}} = \omega_0 a^\dagger a + \omega_0 \sum_{i=1}^N \sigma_i^+ \sigma_i^- + g_D \sum_{i=1}^N  (a  + a^\dagger) (\sigma_i^+ + \sigma_i^-)  $. The inset shows the time evolution of the battery's total energy and ergotropy for $\kappa/\omega_0 = 5 \times 10^{-4}$, a value taken from Ref.~\cite{PhysRevA.98.033803}. The shaded region denotes the energy that cannot be extracted.}
    \label{fig:fig3}
\end{figure}

Next, we consider the ergotropy of the battery in the presence of dissipation. To facilitate a clearer comparison between $\mathcal{E}_B$ and $E_B$, we introduce the figure of merit $\eta=\mathcal{E}_B(\tau)/E_B(\tau)$, defined as the ratio of ergotropy to the total energy of the battery. Compared with dissipation caused by atomic spontaneous emission, we focus more on the dissipation of the photon wave packet during propagation, i.e., cavity modes dissipation. In fact, Perczel et al. have shown that in a MFE lens, the rate at which atoms couple to cavity modes can significantly exceed the rate of spontaneous emission \cite{PhysRevA.98.033803}. We therefore neglect the atomic spontaneous emission and consider only the cavity mode dissipation (See Supplemental Material~\cite{SM_PRL}). The dissipation of the system is described by the master equation $\dot{\rho}(t)=-i[H, \rho] + \sum_{lm} \kappa_{lm} \mathcal{L}_{a_{lm}} [\rho]$, where $\mathcal{L}_{a_{lm}} [\rho]=a_{lm} \rho a_{lm}^\dagger - \frac{1}{2}\{ a_{lm}^\dagger a_{lm}, \rho \}$ represents the dissipative superoperator. We assume that all cavity modes have the same dissipation rate, i.e., $\kappa_{lm}=\kappa$. In realistic MFE structures, mode-dependent losses may arise from factors such as the different spatial distributions of various modes and mode-dependent boundary leakage. These factors can influence the charging dynamics and will be taken into account in future studies. To better illustrate the merits of our MFE lens QB, we contrast it with the efficient wireless charging scheme \cite{PhysRevA.111.042216} and Dicke quantum battery~\cite{PhysRevLett.122.047702}.

\begin{figure}[t]
    \centering
    \captionsetup[subfigure]{labelformat=empty}

    \begin{subfigure}[t]{0.49\columnwidth}
        \centering
        \includegraphics[width=\textwidth]{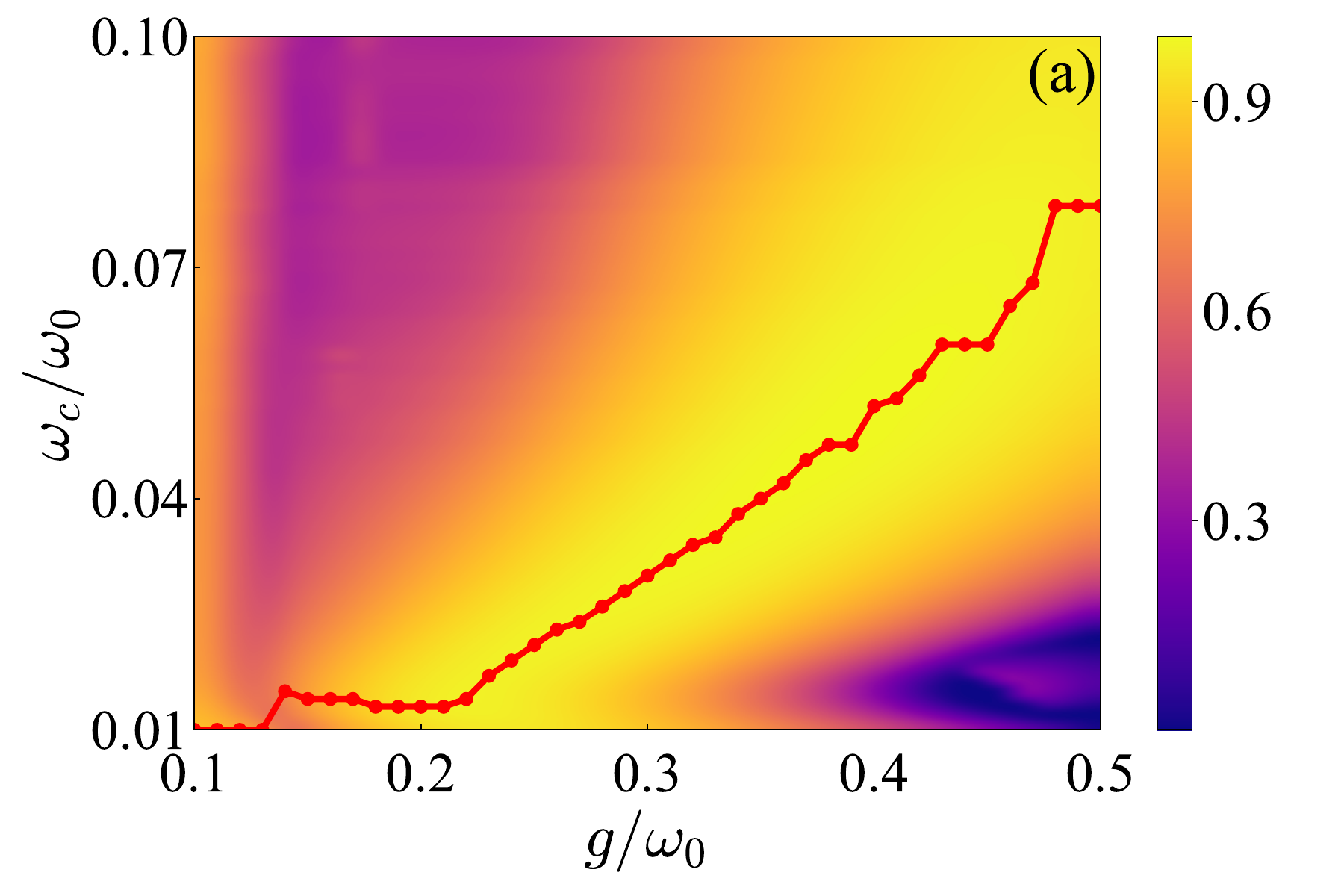}
        \caption{}
        \label{fig:fig4a}
    \end{subfigure}
    \hfill
    \begin{subfigure}[t]{0.49\columnwidth}
        \centering
        \includegraphics[width=\textwidth]{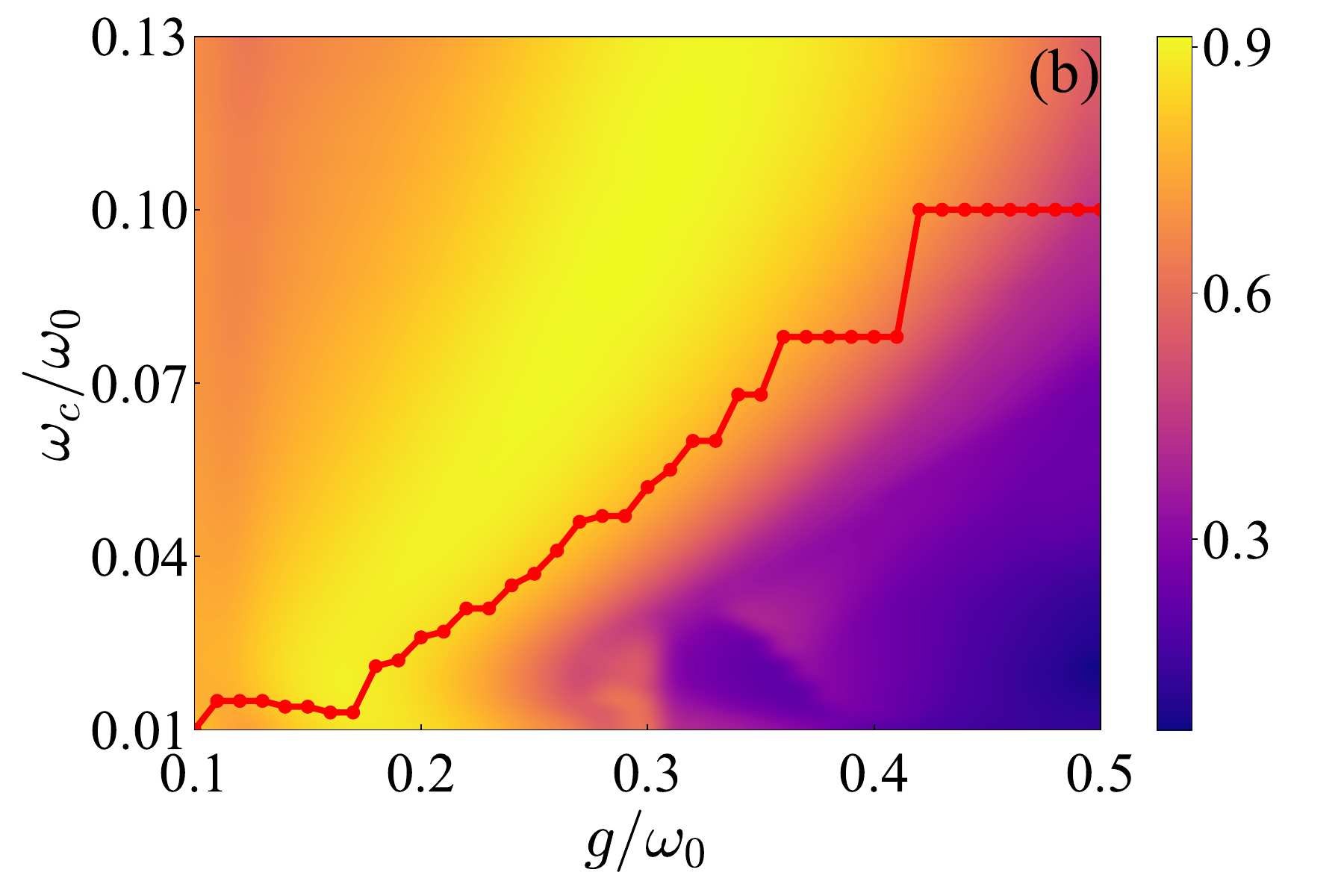}
        \caption{}
        \label{fig:fig4b}
    \end{subfigure}
    \vspace{-7mm}

    \begin{subfigure}[t]{0.89\columnwidth}
        \centering
        \includegraphics[width=\textwidth]{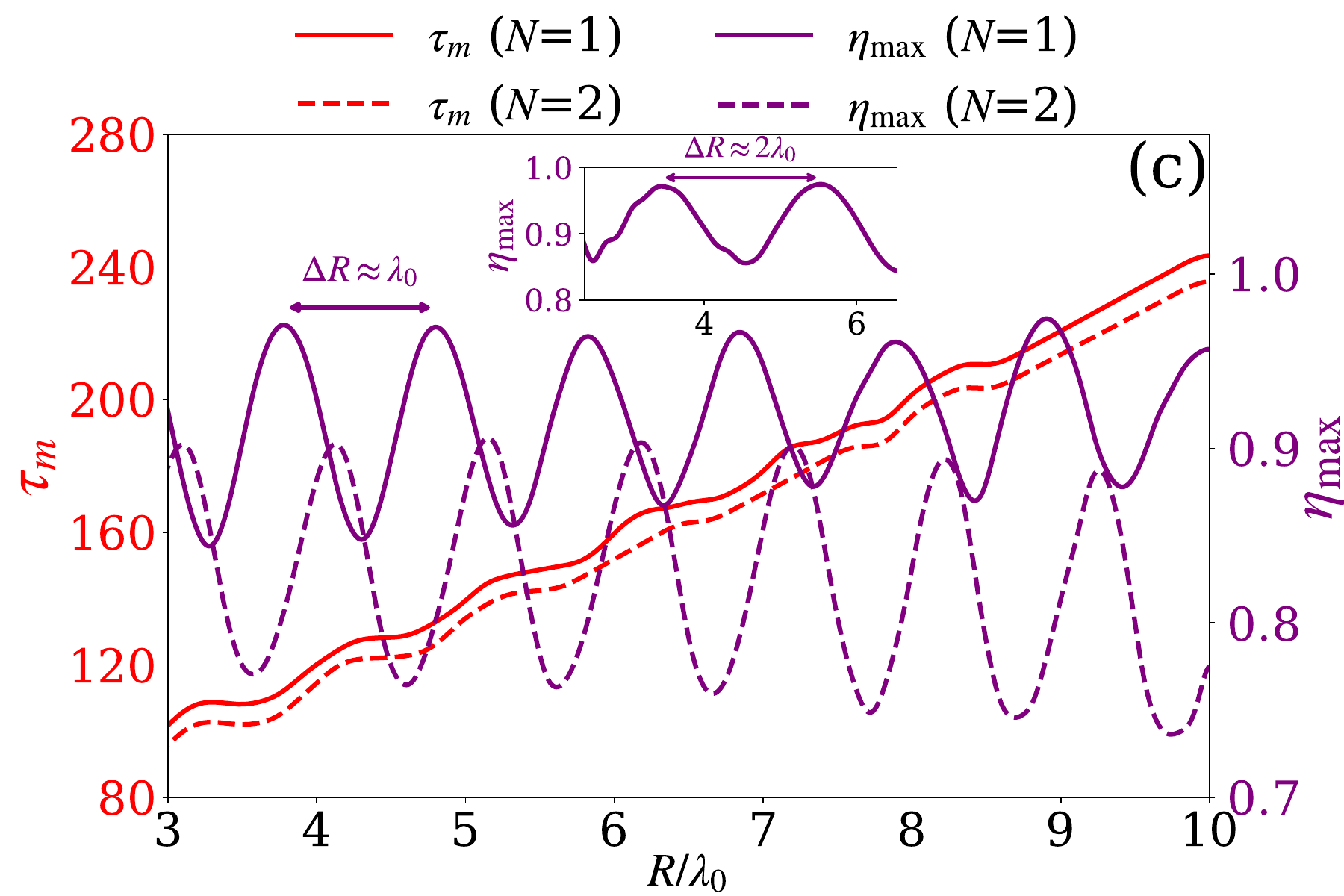}
        \caption{}
        \label{fig:fig4c}
    \end{subfigure}
    \vspace{-10mm}

    \caption{$\eta_{\mathrm{max}}$ as a function of the cutoff frequency $\omega_c/\omega_0$ and the coupling constant $g/\omega_0$ for the cases
of (a) $N=1$ and (b) $N=2$. $\kappa/\omega_0 = 5 \times 10^{-4}$ and the other parameters are the same as given in Fig.~\ref{fig:fig2}. The red dots indicate, for each $g$, the optimal value of $\omega_c$ that maximizes $\eta_{\mathrm{max}}$. (c) Maximum ergotropy extraction ratio $\eta_{\mathrm{max}}$ (right axis) and the corresponding time $\tau_m$ (left axis) are plotted as functions of $R/\lambda_0$. The solid line corresponds to the $N=1$ case, and the dashed line to the $N=2$ case. The main figure uses $n_0=1$ and $\kappa/\omega_0 = 5 \times 10^{-4}$, with all other parameters identical to those in Fig.~\ref{fig:fig2}. The inset shows the variation of $\eta_{\mathrm{max}}$ with $R/\lambda_0$ for $n_0=0.5$ and $N=1$; all other parameters are the same as in the main figure. To better show the variation of $\Delta R$, only a part of the figure is displayed, emphasizing the peak-to-peak spacing $\Delta R$ in $\eta_{\mathrm{max}}$.}
    \label{fig:fig4}
\end{figure}

As shown in Fig.~\ref{fig:fig3}, for low dissipation, the ratio of extractable work to total energy in the MFE lens QB remains at 0.9, representing a substantial improvement over other schemes. Andolina et al. proposed that for finite-size batteries, entanglement between the charger and the battery restricts work extraction~\cite{PhysRevLett.122.047702}. In our proposed scheme, the near absence of entanglement between the charger and the battery allows the maximum extractable work to reach a very high level. On the other hand, we observe that the MFE lens QB is rather sensitive to dissipation. During the transmission window, all of the stored energy is concentrated in the flying photon wave packet; dissipation not only causes energy leakage but also disrupts the wave packet itself, preventing complete energy absorption at the receiver. However, as shown by Perczel et al., cavity mode dissipation in the MFE lens is typically on the order of $\kappa/\omega_0 \sim 10^{-4}$~\cite{PhysRevA.98.033803}. Therefore, in most cases, the MFE lens QB can still maintain its advantage of high ergotropy extraction ratio.

Since ergotropy is an important figure of merit for QBs, it is necessary to investigate its dependence on the system parameters. Owing to the involvement of multiple cavity modes, the system dynamics is complex. Consequently, the maximum ergotropy extraction ratio does not exhibit a simple linear dependence on any single parameter; rather, for a given parameter, there exists an optimal set of choices that maximizes the extractable work. Figure.~\ref{fig:fig4}\subref{fig:fig4a} shows the dependence of the maximum value of $\eta$ on the cutoff frequency $\omega_c$ and the coupling constant $g$ when $N=1$. For $g\in[0.1,0.4]$, $\eta_{\mathrm{max}}$ increases with $g$. For example, when $g/\omega_0=0.4$ and $\omega_c/\omega_0=0.05$, $\eta_{\mathrm{max}}=0.99$, meaning that nearly all of the energy stored in the battery can be perfectly extracted. This behavior can be understood as follows: as $g$ increases, more energy is transferred to the battery, while less energy remains in the charger and the cavity field. Consequently, the entanglement between the battery and both the charger and the cavity field decreases, leading to an overall increase in $\eta_{\mathrm{max}}$ with increasing $g$. A more detailed discussion is provided in the Supplemental Material~\cite{SM_PRL}. For $g\in[0.4,0.5]$, $\eta_{\mathrm{max}}$ slightly decreases as $g$ increases. This arises because $\eta_{\mathrm{max}}$ is also related to the lens radius $R$, which will be addressed later. We also note that while the optimal $\omega_c$ for each $g$ is not strictly monotonic in $g$, it shows an overall increasing trend. For larger $g$, the energy exchange between the atom and cavity modes becomes faster, and the absorption window becomes shorter. A larger $\omega_c$ is therefore required to reduce the temporal width of the wave packet, thereby matching efficient energy absorption. For smaller $g$ below the free spectral range, the system gradually reverts to Rabi oscillations between the charger and the battery. In this regime, the multiple cavity modes play a role analogous to a Markovian dissipative bath: only modes that are resonant with the atom can couple strongly and efficiently to it, enabling high-efficiency energy transfer; modes far from resonance instead serve as channels for energy dissipation. The multiple cavity modes then offer no advantage, so keeping the coupling constant high is favorable. The $N=2$ case shown in Fig.~\ref{fig:fig4}\subref{fig:fig4b} closely resembles the $N=1$ case in Fig.~\ref{fig:fig4}\subref{fig:fig4a}, so we refrain from further discussion. It should be emphasized here that a high value of $\eta$ does not necessarily imply a large absolute amount of ergotropy, since the battery energy may be very small in that case. However, in our scheme, it is possible to simultaneously achieve a high $\eta$ and a large absolute ergotropy. A detailed discussion can be found in the Supplemental Material~\cite{SM_PRL}.

\begin{figure}[t]
    \centering
    \begin{minipage}[t]{1\columnwidth}
        \centering
        \includegraphics[width=\textwidth]{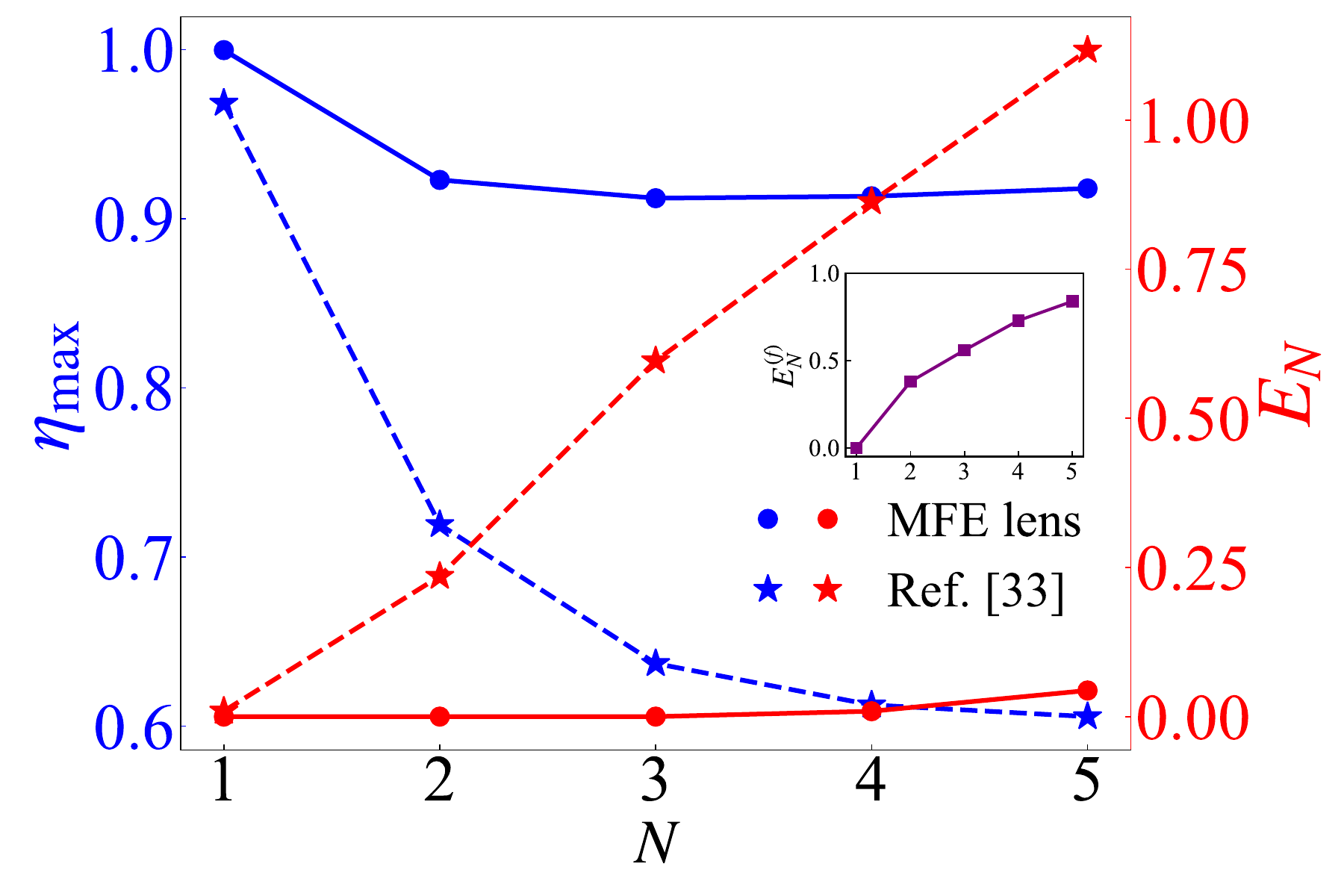}

        \label{fig:5}
    \end{minipage}
       \vspace{-9mm}
     \caption{$\eta_{\mathrm{max}}$ (left axis) and logarithmic negativity (right axis) as a function of $N$ in the absence of dissipation. The logarithmic negativity $E_N$ is evaluated for the entanglement between the charger and the battery when $\eta$ reaches its maximum value $\eta_{\mathrm{max}}$. $g/\omega_0=0.5$. The cutoff frequency $\omega_c$ and the lens radius $R$ are both set to optimal values. The inset shows the logarithmic negativity $E_N^{(f)}$ between the battery and the cavity modes.}
    \label{fig:fig5}
\end{figure}

Besides ergotropy, the charging time of the battery is also an important figure of merit, which can be characterized by the time $\tau_m$ required for the battery to reach its maximum ergotropy extraction ratio, i.e., $\eta(\tau_m)=\max_{\tau}[\mathcal{E}_B(\tau)/E_B(\tau)]$. It is worth noting that the charging time can also be defined as the time required to reach the maximum ergotropy. These two definitions coincide in our scheme, as demonstrated in the Supplemental Material~\cite{SM_PRL}. As noted in the preceding discussion, the time required for energy to be transferred from the charger to the battery is $t_{\mathrm{opt}}$, which is proportional to $Rn_0$. $\tau_m-t_{\mathrm{opt}}$ represents the time interval between the arrival of energy at the battery and the time at which the battery energy reaches its maximum. It is primarily determined by the coupling strength $g_{lm}^{(jk)}$ and therefore exhibits a complex dependence on the coupling constant $g$, the mode function ${f}_{lm}(\boldsymbol{r}_{jk})$, and the cutoff function $J(\omega_l)$. As shown in Fig.~\ref{fig:fig4}\subref{fig:fig4c}, $\tau_m$ generally decreases with decreasing $R$, which is consistent with our earlier analysis. A smaller $R$ implies a correspondingly shorter energy transfer time $t_{\mathrm{opt}}$, and a shorter $t_{\mathrm{opt}}$ naturally leads to a smaller $\tau_m$. Moreover, owing to the collective enhancement, the charging rate for $N=2$ is faster than that for $N=1$. It should be emphasized that increasing $N$ reduces the time interval $\tau_m-t_{\mathrm{opt}}$, whereas decreasing $R$ shortens the energy transfer time from the charger to the battery, $t_{\mathrm{opt}}$. However, this enhancement also has a limit, because $\tau_m$ must satisfy $\tau_m>t_{\mathrm{opt}}$; as $N \to \infty$, $\tau_m$ gradually approaches $t_{\mathrm{opt}}$. Nevertheless, this charging time is very short, and we can verify this with a simple calculation. Experimentally, MFE lens can now be fabricated with micrometer-scale dimensions, i.e., $R\sim \mu m$ \cite{Badri:19}. From $t_{\mathrm{opt}}=R\pi n_0/c$ we obtain $t_{\mathrm{opt}} \sim 10^{-14}$s, which is an extremely short time. Even for the $N=1$ case shown in Fig.~\ref{fig:fig2}, $\tau_m=1.15t_{\mathrm{opt}}$, which is also a very small value. We can compare our system with conventional cavity QED and superconducting circuit QED platforms, where the characteristic interaction timescale is $t\sim 1/g$, with $g$ typically ranging from the MHz to the GHz regime~\cite{PhysRevA.96.031802,Tomonaga2025,Colombe:07}. Consequently, $t \sim 10^{-9}-10^{-6}$s, which is considerably longer than $t_{\mathrm{opt}}$. It should be emphasized, however, that $t_{\mathrm{opt}}$ depends on the lens radius $R$ and thus increases with the lens size. For example, microwave Maxwell fish-eye lenses can have dimensions on the centimeter scale~\cite{Abbasi2019}, in which case the corresponding timescale increases to approximately $10^{-10}$s.

The purple solid and dashed lines in Fig.~\ref{fig:fig4}\subref{fig:fig4c} show the variation of $\eta_{\mathrm{max}}$ (evaluated at time $\tau_m$) with $R$. Remarkably, $\eta_{\mathrm{max}}$ oscillates nearly sinusoidally with $R$, with a peak spacing $\Delta R \approx \lambda_0$. Since the eigenfrequencies $\omega_l$ scale with $R$, changing $R$ effectively alters the spectral distribution of the discrete cavity modes. Suppose that for a particular $R$, where an eigenfrequency $\omega_l$ is resonant with $\omega_0$, both the energy transfer efficiency and $\eta$ are maximized. Varying $R$ detunes mode $l$, reducing $\eta_{\mathrm{max}}$ until another mode $l^{'}$ becomes resonant, yielding another $\eta_{\mathrm{max}}$ peak. From the resonance conditions $\omega_l(R)=\omega_{l^{'}}(R+\Delta R)=\omega_0$, we can simply deduce $\Delta R \propto \lambda_0/n_0$. As seen in Fig.~\ref{fig:fig4}\subref{fig:fig4c}, this behavior is confirmed: varying $n_0$ leads to an inversely proportional change in $\Delta R/\lambda_0$.

Finally, we examine the dependence of $\eta_{\mathrm{max}}$ on the number of atoms $N$ in the system. To better highlight the advantages of our scheme, we compare it with Ref.~\cite{PhysRevA.111.042216} and set the numbers of charger units, battery units, and the initial excitation number of the charger all equal to $N$. For other initial configurations, see the Supplemental Material \cite{SM_PRL}. As shown in Fig.~\ref{fig:fig5}, for both schemes $\eta_{\mathrm{max}}$ decreases with increasing $N$, because the entanglement between the battery and the cavity modes grows as the system size increases. The inset shows the dependence of the logarithmic negativity $E_N^{(f)}$ between the battery and the cavity modes on $N$ in the MFE-lens scheme. As $N$ increases, $E_N^{(f)}$ grows, but its growth rate gradually decreases. This trend is consistent with the behavior of $\eta_{\mathrm{max}}$ in the main panel, which exhibits a sharp initial decrease before gradually approaching a stable value. However, the decay of $\eta_{\mathrm{max}}$ is significantly slower in our scheme. To further clarify the mechanism, the right axis of Fig.~\ref{fig:fig5} shows the bipartite entanglement between the charger and the battery at the maximum of $\eta$. Our scheme maintains negligible entanglement at all times, while that in Ref.~\cite{PhysRevA.111.042216} increases with $N$. This indicates that, as $N$ grows, the battery in Ref.~\cite{PhysRevA.111.042216} exhibits complex entanglement with both the charger and the cavity modes. In contrast, in our scheme the charger and the battery remain nearly separable throughout, so that a relatively high ergotropy extraction ratio is still preserved.

\textit{Conclusions}.---We have proposed a wireless charging scheme for a QB using a Maxwell fish-eye lens, where multimode interference generates a propagating photon wave packet that transfers energy from the charger to the battery without direct interaction or entanglement. This mechanism achieves an extractable work fraction over $90\%$ even under dissipation, with charging times down to the femtosecond scale. After emission, the charger returns to its ground state and can be reset and re-excited by an external pump without waiting for the battery to reach its maximum ergotropy. This enables sequential charging of multiple battery loads and provides a scalable route toward sequentially charged quantum battery networks. Simultaneous parallel charging of multiple loads would require additional resources, such as multiple chargers or mode multiplexing, and is left for future work. This scheme can be implemented on a surface plasmon fish-eye lens platform. A high-refractive-index dielectric layer is deposited on a silver surface, and by varying the height of the dielectric layer, the effective refractive index distribution of the fish-eye lens is engineered. Silicon-vacancy color centers in diamond are used as the quantum emitters~\cite{PhysRevA.98.033803}. Beyond the specific platform, our work highlights the potential of multimode interference as a general strategy for efficient, long-distance energy transfer in quantum systems.

\section*{Acknowledgements}
This work was supported by the National Natural Science Foundation of China (12074070).

\section*{Conflicts of Interest}
The authors declare no conflicts of interest.

\section*{Data Availability Statement}
Data underlying the results presented in this paper are not publicly available at this time but may be obtained from the authors upon reasonable request.

\bibliography{citation}
\end{document}